\documentclass[sigconf, authorversion=false]{acmart}

\usepackage{array}
\usepackage{pdfpages}
\usepackage{xspace}
\usepackage{circledsteps}
\usepackage{algorithm}
\usepackage{algpseudocode}
\usepackage{bbm}
\usepackage{amsmath}
\usepackage{listings}
\usepackage{url}
\usepackage{todonotes}
\usepackage{wrapfig}
\usepackage{textcomp}
\usepackage{subcaption}
\usepackage{lscape}
\usepackage{longtable}
\usepackage{graphicx}
\usepackage{numprint}
\usepackage{enumitem}
\usepackage{adjustbox}
\usepackage{multirow}
\usepackage{color,soul}
\usepackage{forest}

\usepackage{xcolor}
\usepackage{colortbl}
\usepackage{booktabs}

\definecolor{dkgreen}{rgb}{0,0.6,0}
\definecolor{ltgray}{rgb}{0.5,0.5,0.5}

\algdef{SE}[SUBALG]{Indent}{EndIndent}{}{\algorithmicend\ }%
\algtext*{Indent}
\algtext*{EndIndent}

\newsavebox{\largestimage}

\definecolor{string}{HTML}{be681c}

\definecolor{lightgray}{gray}{0.95}
\definecolor{lightpeach}{HTML}{FCE5CD}
\definecolor{softpink}{RGB}{245, 220, 225}
\definecolor{softblue}{HTML}{dae8fc}
\definecolor{lightgreen}{HTML}{eafbe5}
\definecolor{textblue}{HTML}{246adc}

\AtBeginDocument{%
  }

\acmConference[CIDR'27]{17th Annual Conference on Innovative Data Systems Research}{January 24-27, 2027}{Amsterdam, The Netherlands}

\newif\ifshowtodos
\showtodosfalse 

\makeatletter
\def\NAT@def@citea{\def\@citea{\NAT@separator}}
\makeatother

\begin{document}


\title{Rethinking Vector Search in Databases with Local Indexes}

\author{Leonardo Kuffo}
\affiliation{%
  \institution{CWI}
  \city{Amsterdam}
  \country{The Netherlands}
}
\email{lxkr@cwi.nl}

\author{Simon van Noort}
\affiliation{%
  \institution{CWI}
  \city{Amsterdam}
  \country{The Netherlands}
}
\email{simonvannoort@gmail.com}

\author{Peter Boncz}
\affiliation{%
  \institution{CWI}
  \city{Amsterdam}
  \country{The Netherlands}
}
\email{boncz@cwi.nl}

\renewcommand{\shortauthors}{Kuffo et al.}

\begin{abstract}
We propose to rethink vector indexing in databases by adapting vector storage and lookup to the facilities of a DBMS, rather than bolting a vector library onto it. Concretely, we introduce DuckIR---a deep database integration of PDX vector indexing in DuckDB that creates one {\em local index} per DuckDB row group. Doing so defeats many standing vector search problems: it achieves efficient ingestion at any scale, resilience against distribution drift, parallelism of all operations via row groups, and efficient execution of queries that contain both database and vector predicates. We finally argue that the idea of local indexes could also work for other data  (e.g., text, geo) and could facilitate indexing in Data Lakes. We open-source DuckIR as a DuckDB community extension at: \href{https://github.com/cwida/DuckIR}{https://github.com/cwida/DuckIR}
\end{abstract}

\NewDocumentCommand{\colorcodeword}{vv}{%
    \textbf{\texttt{\textcolor{#1}{#2}}}%
}


\newcommand{\cwiparagraph}[1]{\vspace{2mm}\noindent{\bf #1.}}

\newcommand{\cwiparagraphnospace}[1]{\noindent{\bf #1.}}

\maketitle

\section{Introduction}\label{sec:introduction}

Vector similarity search (VSS) has become a fundamental workload in data systems of the AI era~\cite{pan2024survey}. 
In response, virtually every relational DBMS has become {\em vector-extended}. For instance, PostgreSQL via pgvector~\cite{pgvector}, DuckDB via its VSS extension~\cite{duckdbvsscode}, and many other commercial systems~\cite{wei2020analyticdb, scylladbvss}.
\begin{figure}[t]
  \centering
  \includegraphics[width=1.0\columnwidth]{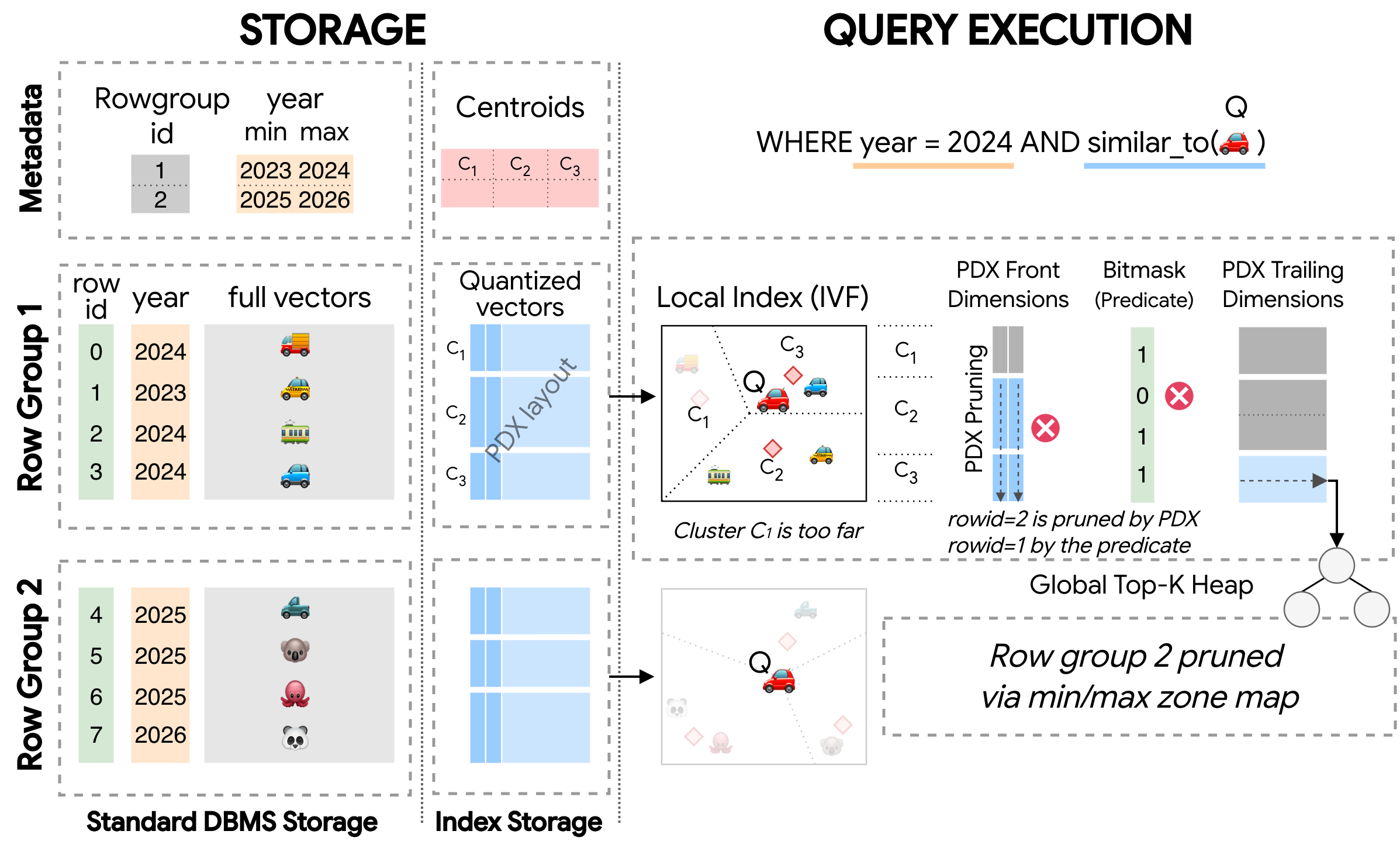}
  \vspace*{-5mm}
  \caption{{\bf Local vector indexes}: each row group carries its own IVF index. A thread evaluates the pushed-down predicate on its row group and immediately searches that row group's index or skips it entirely when no rows survive (row group~2). Adaptive scan order can intertwine predicate evaluation with vector pruning strategies (PDX). All threads share one concurrent top-$k$ heap.}
  \label{fig:local}
\vspace*{-4mm}
\end{figure}
However, the dominant integration approach is to {\em bolt on a vector index} to the database (using libraries like USearch~\cite{usearch} or Faiss~\cite{douze2025faiss}) by wrapping it behind a \texttt{CREATE INDEX} statement and adapting the system to fit the index~\cite{liu2026fast, scylladbvss, duckdbvsscode}. Consequently, the index itself remains a decoupled monolithic, opaque blob that is largely unaware of the database around it. We identify four problems with this approach:

\cwiparagraph{Architectural mismatch} A monolithic index is ignorant of the storage layout, parallelism model~\cite{leis2014morsel}, buffer management, and transactional semantics of its database host. Specifically, database DML requires concurrency control, isolation, and alignment with the persistence mechanism of its transaction model. These requirements typically cannot be met by a bolted-on vector library. 

\cwiparagraph{Ingestion cost} The de facto index type for these integrations is a graph-based vector index (e.g., HNSW~\cite{hnsw}, DiskANN~\cite{filtereddiskann}). However, these indexes consume memory proportional to their edge structure and are expensive to build, taking hours for large datasets~\cite{surveygraph}. This makes them a poor fit for analytical DBMS, where large batches of new data arrive continuously and users expect queries to incorporate them quickly.

\cwiparagraph{Drift} The distribution of newly inserted vectors can diverge from the one on which the index was built~\cite{xu2023spfresh, mohoney2025quake, vibe}. In the case of partition-based indexes (e.g., IVF~\cite{douze2025faiss}), the centroids that were trained on early vectors might not represent newer incoming vectors. Similarly, in graph indexes, entry points and edges become stale, while deletions accumulate as tombstones. Systems therefore perform regular {\em full index rebuilds} which would take the system offline, but as this is usually not acceptable, they require duplicating resources to do this in the background. Alternatively, indexes must incorporate incremental maintenance mechanisms that carry execution, storage, and tuning cost~\cite{xu2023spfresh,mohoney2025quake, singh2021freshdiskann}.

\cwiparagraph{Filtered search} SQL makes it trivial to combine a top-$k$ vector similarity search with arbitrary \texttt{WHERE} predicates. These so-called {\em hybrid} queries can be highly selective~\cite{iff2025benchmarking, filteredpostgresql}. Two strategies might be pursued. {\em Post}-filtering (i.e., run the index search, then filter) can fail to produce results on predicates that filter out most rows. 
On the other hand, {\em pre}-filtering (filter first, then somehow run the vector search) can only start probing the vector index after knowing all qualifying \texttt{rowids}, since the search in the vector index will encounter \texttt{rowids} from all over a table~\cite{filteredpostgresql}. This imposes a hard barrier between database execution and index search. 

\vspace{2mm}
We argue that these are not four independent issues but one: {\em the vector index is designed against the database instead of with it}. Our solution is to revamp the design of vector indexes. Instead of maintaining one global index for all vectors, we propose having one {\bf local index} per {\em row group} (Figure~\ref{fig:local}). A {\em row group} is a horizontal partition of roughly 120K rows that column stores like DuckDB (but also file formats like Parquet and Lance) already use as their unit of storage, compression, statistics, and {\em morsel-driven} parallelism. Some native vector systems shard indexes by storage segment for scale-out~\cite{wang2021milvus,chen2024singlestore}. We take this idea a step further for analytical DBMSs by treating the index as {\em per-block metadata} built alongside ingestion, pruned with zone maps, searched with morsels, and intertwined with relational predicate evaluation.

At first glance, a per-row-group local index may seem inefficient, since many small indexes require probing more partitions than a single global index to achieve a specific level of \textit{recall}. However, two advances help address this: the PDX data layout~\cite{kuffo2025pdx}, along with its dimension-pruning distance kernels, makes probing a cluster cheap. PDX combined with the SuperKMeans clustering library~\cite{kuffo2026super} made partition-based index search competitive with graph-based ones while significantly reducing construction costs. This enables indexing every row group ingested without significant delay. 
The compound architectural benefits for data systems are:

\begin{itemize}[leftmargin=3.5mm,itemsep=0.5mm]
    \item {\bf Parallel and incremental ingestion.} In analytical systems, row groups are ingested in parallel. Using local vector indexes, each thread indexes and quantizes its own row group, effectively integrating index construction into the data ingestion pipeline.
    \item {\bf Out-of-core execution.} Local indexes are built and searched one at a time, enabling out-of-core execution regardless of data size, as row groups contain a fixed amount of data.  
    \item {\bf Drift resilience.} In columnar stores, a row group tends to be written once and never changed (update=delete+insert; deletes go into an external bitmap). As new vector embeddings with potential drift are inserted, they land in new row groups whose local indexes fit the shifted distribution. As a result, regular expensive global rebuilds to combat drift are no longer necessary. 
    \item {\bf Intertwined filtered vector search.} Analytical databases push-down predicates into scans where they are efficiently evaluated using vectorized execution~\cite{boncz2005monetdb}. Depending on predicate selectivity, we can adapt the execution order and intertwine PDX-based pruning with predicate evaluation. Also, using min/max zone maps on structural predicates, we can sometimes prune row groups such that a local index search is skipped entirely.
    \item {\bf Lake-Friendly.} Row groups are the natural unit for intra-query parallelism, out-of-core processing, and (eventually) data lakes, where per-row-group index metadata can travel with immutable files. We believe our local index design can extend to columnar file formats (Vortex, Lance, FastLanes), data lakes (Delta/Iceberg, DuckLake), and other index types (text, geo).
\end{itemize}

\noindent
We built this architecture as {\bf DuckIR}\footnote{\url{https://github.com/cwida/DuckIR}}, an open-source DuckDB extension, and report on its design and evaluation. DuckIR constructs indexes up to 30$\times$ faster than DuckDB's HNSW-based VSS extension using 30--50\% less memory (up to 87\% less with quantization), delivers competitive unfiltered search throughput, and dominates on highly selective filtered queries, where
many SOTA approaches for filtered search fail~\cite{iff2025benchmarking}. DuckIR is fully integrated with DuckDB's query execution, predicate pushdown, out-of-core query processing, checkpoints, and crash recovery. DuckIR is available as a DuckDB community extension\footnote{\url{https://duckdb.org/community_extensions/extensions/duckir}}.

\pagebreak

\section{Background}\label{sec:background}

\cwiparagraphnospace{Partition vs.\ graph indexes} Approximate VSS indexes avoid computing the distance from the query to every vector in the collection by routing queries to their nearest neighbors. Search \textit{quality} is measured with \textit{recall}: the proportion of retrieved neighbors that are true nearest neighbors of the query. Graph-based indexes such as HNSW~\cite{hnsw} greedily traverse a hierarchical proximity graph. Graph indexes deliver the highest search throughput but are slow to build, expensive to update, and memory-hungry~\cite{surveygraph}. On the other hand, partition-based indexes such as IVF~\cite{douze2025faiss} cluster the vectors (with $k$-means) into partitions represented by centroids. In IVF, a search first ranks centroids by their distance to the query and probes only the \texttt{n\_probe} closest partitions. IVF indexes are faster to build and update while consuming far less memory than graph indexes. However, they suffer from lower query throughput~\cite{douze2025faiss}.

\cwiparagraph{PDX and SuperKMeans} Recently, partition-based indexes have become competitive with graph-based ones in query throughput~\cite{vibe, kuffo2025pdx}. PDX~\cite{kuffo2025pdx} is a data layout that stores the vectors of a partition in a column-major, per-dimension layout, enabling {\em dimension pruning} within a SIMD-friendly distance-calculation kernel. The idea behind dimension pruning is to abort a distance calculation for a vector as soon as its partial distance is deemed unlikely to reach the current top-$k$. On the other hand, SuperKMeans~\cite{kuffo2026super} accelerates the creation of IVF indexes ($k$-means clustering) by also using PDX and pruning, exploiting highly optimized matrix multiplication (GEMM) kernels. Together, they make IVF competitive with HNSW search at over 50$\times$ lower construction cost. Furthermore, scalar quantization to 8-bit integers (SQ8) shrinks vectors 4$\times$ and speeds up SIMD kernels, at a small recall cost. SAQ compresses vectors 8$\times$ by dynamically allocating bits, assigning wider bit-widths to more important dimensions~\cite{saq}. SAQ is the SOTA in terms of recall vs. compression~\cite{surveyquantization}. In DuckIR, we have made SAQ competitive in scan speed by adapting it to work with PDX's pruning.

\cwiparagraph{DuckDB execution and storage} DuckDB~\cite{raasveldt2019duckdb} organizes tables into {\em row groups} of up to 122\,880 rows. Within each row group, data is stored in a columnar fashion, with min-max statistics (zone maps) per column. In DuckDB, query execution uses morsel-driven parallelism~\cite{leis2014morsel}, where the row group serves as the morsel: each row group is processed by exactly one thread (a property our operators exploit), in vectorized chunks of 2048 rows.

\cwiparagraph{Vector-augmented queries} Traditional predicates can be combined with vector search through different strategies: {\em pre-filtering} (evaluate the predicate first, then search only the surviving vectors), {\em post-filtering} (vector search first, then filter the top-$k$ results), {\em in-filtering} (filter during index traversal), or by utilizing specialized hybrid indexes designed for specific attributes and  types~\cite{filtereddiskann, patel2024acorn}. No single approach wins across selectivities~\cite{iff2025benchmarking}. Post- and in-filtering degrade or fail on highly selective predicates. Pre-filtering can handle highly selective predicates but incurs the cost of evaluating the predicate on all rows. This cost can exceed that of a vector index scan, particularly in systems that do tuple-at-a-time processing~\cite{filteredpostgresql}. However, an analytical engine that uses vectorized evaluation of filters and zone maps can significantly reduce this cost. \texttt{JOIN}s can also be vector-augmented~\cite{vectoraugmentedqueries} (e.g., a \texttt{LATERAL JOIN} between two tables based on the similarity of their embeddings). 

\section{Local Vector Indexes}\label{sec:design}

The core design decision of DuckIR is to align the index with the storage and parallelism unit of the system. We do so by creating one local IVF index per row group (Figure~\ref{fig:local}), bundled into a single logical database index created with a \texttt{CREATE INDEX} statement. In Section~\ref{sec:evaluation}, we compare our approach with a {\em global} IVF over all vectors, integrated through the same pre-filtering pipeline. We now examine the advantages and limitations of local indexes.

\cwiparagraph{Construction becomes part of ingestion} $k$-means clustering with Lloyd's algorithm costs $O(n\,c\,d)$ for $n$ $d$-dimensional vectors and $c$ clusters. A global index conventionally uses $c \approx \sqrt{n}$ clusters~\cite{douze2025faiss}, while a local index clusters each row group independently with a $c' \ll c$ per group. This process is {\em embarrassingly parallel}, as each thread clusters the row group it just ingested without synchronization. This means that freshly loaded data can be indexed while it streams in, and appending new row groups never touches existing local index states. Additionally, index construction can go beyond memory, as only one row group needs to be in memory at a time. Note that many small indexes will store more centroids in total, resulting in larger metadata. In 113M $\times$ 1024 embeddings, index overhead grows from $\sim$0.01\% to $\sim$0.1\% of the data size.

\cwiparagraph{Drift resilience} When the embedding distribution shifts over time (e.g., new topics in a document corpus), a global partitioning degrades and must be retrained over all $n$ vectors~\cite{xu2023spfresh,mohoney2025quake}. Local indexes naturally handle drift between row groups, as each new row group gets centroids fitted to its own distribution. Furthermore, drift occurring within one row group of $\sim$120K consecutive vectors is handled by that group's own clustering. As a result, the degradation cliff that forces global rebuilds is eliminated since the local index quality stays stable. Note that in columnar stores, row groups are usually immutable and appends create new row groups. Infrequent compaction of deleted rows rewrites the few most empty row groups, which triggers re-indexing of that data only (cheap thanks to SuperKMeans). 

\cwiparagraph{Intra-query parallelism} In traditional pre-filtering, vector search starts only after the predicate has been evaluated for every tuple. In PostgreSQL, predicate evaluation is a bottleneck of filtered VSS queries~\cite{filteredpostgresql}. With local indexes, filtering and index search {\em fuse}. A thread filters its row group and immediately searches its local index, pushing candidates into a shared top-$k$ heap (Figure~\ref{fig:local}). As a result, vector search inherits morsel-driven parallelism.

\cwiparagraph{Row group pruning} DuckDB already skips row groups whose zone maps prove that no row can satisfy the predicate. Local indexes extend this skipping to vector search so that a pruned row group's index is never even consulted. This is especially useful when the filter attribute correlates with insertion order (e.g., time, identifiers, and categories), which is common in practice and the same correlation that makes zone maps effective. In these scenarios, selective queries touch only a few local indexes. The same mechanism sets the ground for out-of-core processing as a thread only needs one row group's vectors and index in memory at a time.

\cwiparagraph{The cost: probing overhead} Our design hurts the performance of unfiltered search. If vectors are distributed identically across row groups, a local search must probe \texttt{n\_probe} clusters in {\em every} row group to approach the recall of a global index from \texttt{n\_probe} probes total. This is because nearby vectors that a global index would co-locate in one cluster are scattered across row groups. In single-threaded experiments, we measured up to 60\% lower throughput than the global baseline on 1M-vector datasets (Section~\ref{sec:evaluation}). Asymptotically, however, unfiltered query work grows {\em linearly} in the number of row groups, versus $\sim\!\sqrt{n}$ for a global IVF. At 1B vectors, ranking the centroids of all $\sim$8,100 row groups alone costs millions of distance computations. Filtered and time-correlated workloads sidestep this via pruning. Unfiltered workloads in distributed cloud platforms (e.g., MotherDuck, DuckDB Scales) can distribute a single query's work across workers, with each worker processing one or more row groups. For single-node settings, a natural fix is to create hierarchy through a coarse global index over all local centroids that ranks row groups and lets the search probe them lazily (best-first) while keeping construction, maintenance, and storage strictly local. This two-level design is our path to lakehouse scale without returning to global indexing (ongoing work).

\section{DuckIR}\label{sec:implementation}

DuckIR is a C++ DuckDB community extension built on the PDX~\cite{kuffo2025pdx} and SuperKMeans~\cite{kuffo2026super} libraries.\footnote{\url{https://github.com/cwida/PDX}, \url{https://github.com/cwida/SuperKMeans}} It registers an index type and three physical operators (index creation, index scan, and index join). Users keep DuckDB's existing VSS syntax: after \texttt{CREATE INDEX i ON t USING DuckIR(emb)}, a query with the shape: \texttt{SELECT ... ORDER BY array\_distance(emb, \$q) LIMIT k;} with or without a \texttt{WHERE} clause, is rewritten by our optimizer rules from an exact-search plan into an index scan.

\cwiparagraph{Index creation} The creation operator implements DuckDB's parallel \texttt{Sink} interface. Each thread buffers the \texttt{rowid} and embedding chunks of its current row group. When all the chunks of the row group arrive, it clusters the buffered row group with SuperKMeans, assigns vectors to clusters, optionally quantizes the vectors (8-bit SQ or 4-bit SAQ), and lays the clusters out in the PDX layout. This pipeline exploits the one-thread-per-row-group guarantee. Finally, \texttt{Finalize} registers the local IVFs as one logical DuckDB index.

\cwiparagraph{Filtered search} The filtered index scan implements \texttt{Sink} and \texttt{Source}. The pushed-down predicate is evaluated by DuckDB's normal scan (parallel, zone-map-accelerated), which feeds surviving \texttt{rowid}s into our \texttt{Sink}. Once a thread has collected all survivors of a row group, it builds a selection bitmask, ranks that row group's centroids against the query, and probes its \texttt{n\_probe} best clusters. Clusters or whole row groups without surviving rows are skipped. All threads share one top-$k$ heap whose current $k$-th distance also serves as the global pruning threshold for PDX's dimension pruning kernels. Because highly selective filters may leave the heap with fewer than $k$ results after the initial probes, an {\em iteration mechanism} in \texttt{Finalize} schedules additional probe rounds until either the heap holds $k$ results or all clusters have been probed. This guarantees $k$ results whenever they exist and spares users from hand-tuning \texttt{n\_probe} per query. Finally, \texttt{Source} fetches the projected columns for the winning \texttt{rowid}s via DuckDB's storage API (late materialization inside the operator).

\cwiparagraph{Intertwined, not strictly pre-filtered} Although we evaluate predicates first, the integration is not textbook pre-filtering. Skipping filtered-out vectors via branching when $>$20\% of rows survive would break the sequential, SIMD-friendly access pattern PDX depends on~\cite{kuffo2025pdx}. When $>$20\% of rows survive, the kernel starts distance calculation over all vectors in a probed cluster and applies the selection bitmask together with adaptive dimension pruning (Figure~\ref{fig:local}), resulting in a search whose work adapts to the filter's selectivity. The top-$k$ threshold tightens as neighbors are found, so far-away vectors are abandoned after a few dimensions.  

\cwiparagraph{Maintenance} Local indexes are maintained alongside the DuckDB table they index using the LIRE protocol from SPFresh~\cite{xu2023spfresh}. Each local index remains synchronized with DuckDB's physical row groups. Thanks to local indexes, maintenance is cheap, as only one row group (i.e., the trailing one) receives new rows. This allows DuckIR to keep only the trailing row group RAM resident. As a result, insertion speed remains constant, even in collections larger than memory. However, bookkeeping mirrors of DuckDB's physical row groups is not trivial. Our index is a \texttt{BoundIndex}, meaning it is tied to table maintenance operations via hooks. The \texttt{Insert} hook runs on commit and provides our API with the \texttt{rowids} that were committed. However, it does not tell us \textit{which} physical rowgroup the \texttt{rowid} will fall into. To address this, we only buffer \texttt{rowids} on \texttt{Insert}. The next lookup to the index triggers a synchronization step (\texttt{Sync}) that materializes the vectors of the buffered \texttt{rowids} into the local indexes' mirrors, now that we know their physical row groups. On the other hand, in the \texttt{Delete} hook, we register these as tombstones in each local index, which our pruning kernels also skip adaptively. The local index layout is compacted only when 10\% of a row group's rows are deleted. In the (rare) case when DuckDB merges row groups, only the affected local indexes are rebuilt. 

\cwiparagraph{Transactions and concurrency control} DuckIR supports concurrent writers and readers and leaves transaction management to DuckDB. The table remains the single source of truth under DuckDB's MVCC, while the vector index holds only the latest committed version of the data. Within the index, a readers-writer lock is held in shared mode by searches and in exclusive mode by \texttt{Sync}, which reads the table as of the latest commit. Note that changes of running or rolled-back transactions never reach the vector index because DuckDB invokes the \texttt{Insert} and \texttt{Delete} hooks at commit time. This results in a transaction not finding its own uncommitted inserts (limitation). Another limitation of our design is that snapshot visibility is enforced only after the vector search, when the operator fetches the top-$k$ \texttt{rowids} through the querying transaction, which discards the rows it cannot see. As a consequence, fewer than $k$ rows might be returned. Nevertheless, our strategy of buffering \texttt{rowids} on \texttt{Insert} into a concurrent buffer paves the way for a multi-versioned index that provides snapshot isolation (ongoing work).

\cwiparagraph{Persistence} DuckDB's \texttt{BufferManager} persists and reads data from secondary storage in fixed-size blocks (256 KiB by default). Before reading, blocks are pinned in memory, guaranteeing they are not evicted. Unpinning a block allows the DuckDB buffer manager to evict it under memory pressure using a Least Recently Unpinned policy across all blocks. 

\begin{figure}[t!]
\centering
\includegraphics[width=1.0\linewidth]{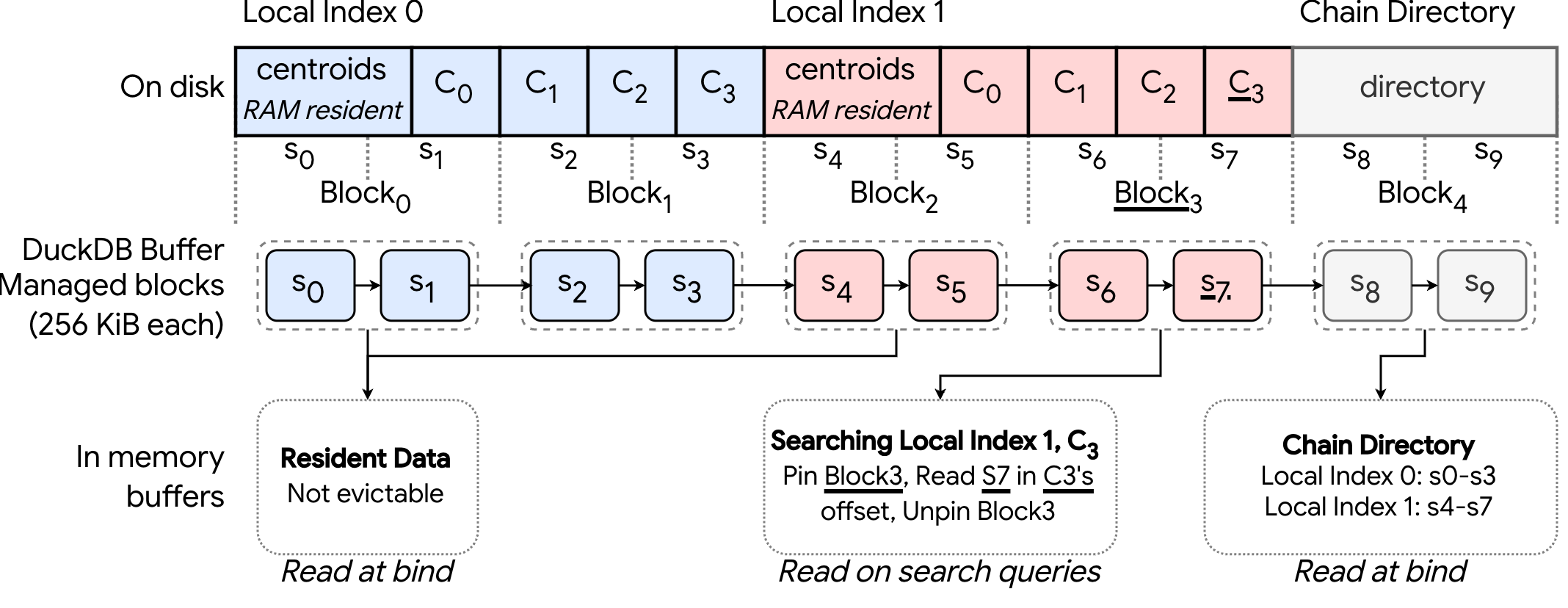}
\vspace*{-8.0mm}
\caption{Each local index (one per row group) is serialized as one byte stream and cut into fixed-size segments ($S_{i}$), two per DuckDB block ($B_{i}$), each pointing to the next. A directory chain records each local index's segments. Binding the index reads only the directory and each local index's RAM resident data. Vector queries read clusters ($C_{i}$) on demand into buffers that DuckDB can evict.}
\vspace*{-4.0mm}
\label{fig:persistence}
\end{figure} 

DuckIR adheres to DuckDB \texttt{BufferManager} by storing its index in DuckDB blocks. Each local index (one per row group) is serialized into a chain of fixed-size segments (two segments per block), each pointing to the next. A segment is half a block because of limitations in DuckDB's index storage allocator. A directory chain acts as the index's entry point, recording each local index's row range and every segment in its chain. Figure~\ref{fig:persistence} presents this storage layout, inspired by the official DuckDB VSS extension. When the index is bound, DuckIR loads only the data that must remain RAM resident: row-to-cluster mapping and centroids. This RAM resident data counts toward DuckDB's memory limit, but it cannot be evicted (ongoing work). 

DuckDB's checkpoints persist on disk only the blocks of local indexes that changed since the last checkpoint. When a checkpoint merges or drops row groups, we drop and rebuild only the affected local indexes. On a crash, DuckIR performs WAL recovery and reconciles its mirrors with DuckDB's physical row groups. 


\cwiparagraph{Out-of-core} 
During ingestion, available memory determines how many row groups can be indexed concurrently, with each row group requiring memory proportional to its size. Thus, memory requirements are bounded by the size of a single row group. During search, clusters are paged and pinned individually as needed (Figure~\ref{fig:persistence}) and spilled under memory pressure. We incorporate three techniques to leverage the relatively large block size of DuckDB (256 KiB) when doing out-of-core vector search queries: i) clusters are organized in nearest-neighbor order~\cite{remoteann}, so that a single fetch from storage brings clusters that are potentially needed together for a query. ii) We maintain an in-memory tiered cache of ``hot'' clusters using DuckDB's eviction queues. Hot clusters are clusters that are frequently queried in the current workload--a common behavior in vector search workloads~\cite{mohoney2025quake}. iii) We minimize the number of clusters fetched by using 1-bit RaBitQ sketches~\cite{remoteann}. 

DuckDB exposes 6 queues for block eviction in managed buffers. When a block is unpinned, its buffer is added to a default queue, but its creator can place it in any of the 6 queues. Each queue works under a Least Recently Unpinned eviction policy. Therefore, if a block is placed in the 1st eviction queue, DuckDB will only evict it after having evicted all blocks in the lower queues. This lets us design a tiered cache, in which clusters that we detect as "hot" based on their use frequency are placed in a higher eviction queue. 

Keeping 1-bit RaBitQ codes for every vector helps us determine with high confidence whether any vector within a cluster can qualify as a nearest neighbor in a (filtered) search~\cite{remoteann}, allowing us to prune the entire cluster. Evaluation of sketches is also intertwined with tombstones. Sketches reside in secondary storage and use a tiered cache (hot vs. cold) using DuckDB's eviction queues. Under memory pressure, our tiered cache design makes DuckDB evict data in this order: cold clusters (evicted first), hot clusters, cold sketches, hot sketches (evicted last). Note that PDX-pruning kernels are as fast as probing the 1-bit sketches, so the sketches are only used when the vectors live in secondary storage. 



\begin{table}[t!]
\renewcommand{\tabcolsep}{1.5pt}
\centering
\caption{Vector embedding datasets used for evaluation}
\vspace*{-4mm}
\label{tab:datasets}
\resizebox{1.0\columnwidth}{!}{%
\begin{tabular}{lllccc}
\hline
\multicolumn{1}{l}{\textbf{Name}} & \multicolumn{1}{l}{\textbf{Embeddings}} & \textbf{Model} & \textbf{\# Vectors} & \textbf{Dim.} & \multicolumn{1}{c}{\textbf{Size (GiB)$\uparrow$}} \\ \hline
Cohere113M~\cite{datasetcohere}    & Text  & EmbedV3~\cite{datasetcohere}     & 113,522,427 & 1024 & 432.97 \\ \hline\hline
Cohere6M~\cite{datasetcohere}    & Text  & EmbedV3~\cite{datasetcohere}     & 6,021,120 & 768 & 17.23 \\ 
arXiv~\cite{iff2025benchmarking}     & Text  & StellaENV5~\cite{zhang2024jasper}   & 1,200,000  & 1024 & 4.58  \\
Agnews~\cite{mxbaidataset}      & Text  & MXBAI         & 769,382    & 1024 & 2.93  \\
OpenAI~\cite{datasetopenai}     & Text  & OpenAI          & 500,000    & 1536 & 2.86  \\
Cohere1M~\cite{datasetcohere} & Text  & EmbedV3     & 1,000,000    & 768  & 2.86  \\
SIFT5M  & Image & SIFT           & 4,999,000  &128  & 2.38  \\
\hline
\end{tabular}
}
\vspace*{-4mm}
\end{table}

\section{Evaluation}\label{sec:evaluation}

We run experiments on a Zen 4 CPU (Ryzen 9 7900, 3.7 GHz, 12 cores, 64\,GiB RAM) on the datasets presented in Table~\ref{tab:datasets}. We compare DuckIR (local indexes and the global IVF baseline) to DuckDB's exact search, DuckDB-VSS (HNSW), and PostgreSQL pgvector (HNSW and IVF), all in-memory. DuckDB exact search performs a brute-force scan of all vectors in the collection and thus achieves perfect recall. IVF competitors use identical clusters counts (following pgvector's advice of $\frac{n}{1000}$ clusters up to 1M rows, and $\sqrt{n}$ above 1M), and the HNSW competitors use identical construction parameters (\texttt{M}=16 and \texttt{ef\_construction}=128). We report serial throughput (QPS: queries-per-second) versus \textit{recall@10} over 1000 queries per point. \textit{Recall@k} measures the proportion of true nearest neighbors (i.e., the ground truth computed with exact search) retrieved among the top-$k$ results. In IVF indexes, \textit{recall} can be tuned by varying the number of clusters probed (\texttt{n\_probe}) during search. Similarly, in HNSW, the {\texttt{ef\_search}} parameter tunes \textit{recall}. Our benchmarks extend VectorDBBench and are open-source\footnote{\href{https://github.com/Noorts/vss-benchmarks}{github.com/noorts/vss-benchmarks}, \href{https://github.com/noorts/vectordbbench}{github.com/noorts/vectordbbench}}.



\subsection{Ingestion speed and memory footprint}
Table~\ref{tab:construction} shows the index construction time for DuckIR against its competitors (in seconds). In this experiment, we used all the available threads. The results show that local indexes are 11--33$\times$ faster to build than DuckDB-VSS HNSW. Our biggest dataset (Cohere6M) is indexed in just 48 seconds versus 18 {\em minutes} for HNSW. In all cases, pgvector HNSW index construction is the slowest. 
In terms of memory footprint, the memory overhead of DuckDB-VSS HNSW in Cohere6M and SIFT5M is more than the size of the vectors themselves. In contrast, DuckIR overhead is at most 2\% of the size of the vectors. 


\pagebreak

\subsection{Unfiltered search}
\begin{figure*}[t!]
\centering
\includegraphics[width=1.0\linewidth]{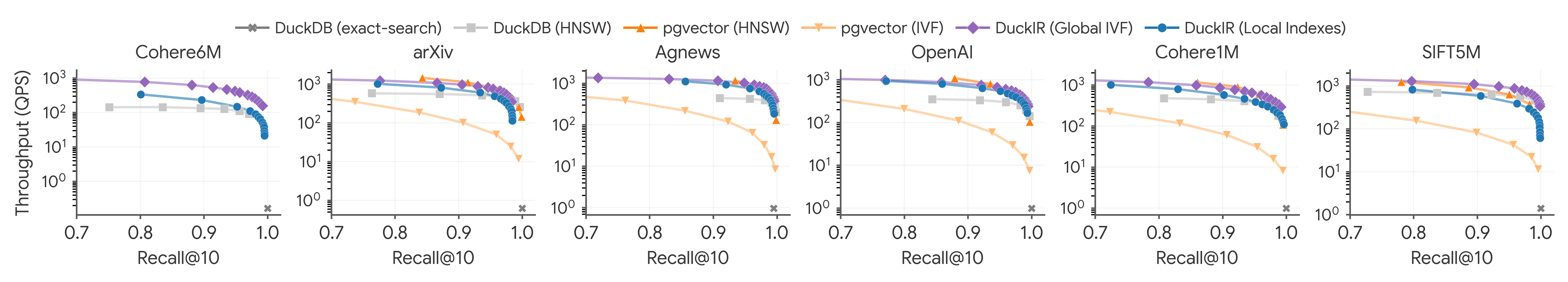}
\vspace*{-9.0mm}
\caption{Performance comparison on unfiltered search. IVF is competitive with HNSW thanks to dimension pruning (PDX). Local indexes incur the overhead of probing many smaller indexes. On the other hand, pgvector IVF search performance lags. \textit{Cohere6M shows no show results for pgvector because index construction did not finish}.}
\vspace*{-4.0mm}
\label{fig:unfiltered}
\end{figure*}

Figure~\ref{fig:unfiltered} shows the
QPS--recall tradeoff of competitors across datasets for single-threaded, unfiltered search. DuckIR global IVF {\em matches or beats} HNSW variants in most datasets, confirming that PDX-based IVF closes the gap between IVF and HNSW search speed. On the other hand, local indexes fall behind the global baseline because they incur the overhead of probing more clusters, resulting in 10--60\% lower QPS than global IVF at 90\% recall. However, we believe that the data-management advantages of local indexes outweigh this throughput penalty. Local indexes match or approach HNSW throughput at recall up to $\sim$95\%. Finally, DuckDB's exact search is slower than 1 QPS across datasets, showing the importance of indexes for high query throughput.



\begin{table}[t!]
\renewcommand{\tabcolsep}{3.0pt}
\centering
\caption{Index construction time in seconds across datasets. Local indexes outperform all competitors, being up to 33$\times$ faster than DuckDB VSS HNSW (speedup in parentheses). An $\times$ indicates that index creation started spilling to disk.}
\vspace*{-4mm}
\label{tab:construction}
\resizebox{1.0\columnwidth}{!}{%
\begin{tabular}{lccccc}
\hline
 & \textbf{\begin{tabular}[c]{@{}c@{}}DuckDB\\HNSW\end{tabular}} & \textbf{\begin{tabular}[c]{@{}c@{}}pgvector \\HNSW\end{tabular}} & \textbf{\begin{tabular}[c]{@{}c@{}}pgvector \\IVF\end{tabular}} & \textbf{\begin{tabular}[c]{@{}c@{}}DuckIR\\Global IVF\end{tabular}} & \textbf{\begin{tabular}[c]{@{}c@{}}DuckIR\\Local Indexes\end{tabular}} \\ \hline
\textbf{Cohere6M} & 1104.9 & $\times$ & $\times$ & 94.5 & \textbf{48.2 (23$\times$ faster)} \\
\textbf{arXiv} & 134.7 & 188.8 & 47.5 & 28.3 & \textbf{9.9 (14$\times$ faster)} \\
\textbf{Agnews} & 101.0 & 150.8 & 26.8 & 18.3 & \textbf{8.2 (12$\times$ faster)} \\
\textbf{OpenAI} & 115.4 & 144.6 & 19.8 & 25.2 & \textbf{11.0 (11$\times$ faster)} \\
\textbf{Cohere1M} & 135.8 & 162.8 & 31.4 & 15.1 & \textbf{6.5 (21$\times$ faster)} \\
\textbf{SIFT5M} & 223.9 & 375.3 & 58.1 & 7.3 & \textbf{6.7 (33$\times$ faster)} \\
\hline
\end{tabular}
}
\vspace*{-3mm}
\end{table}

\subsection{Filtered search}
\begin{figure}[t!]
\centering
\includegraphics[width=1.0\linewidth]{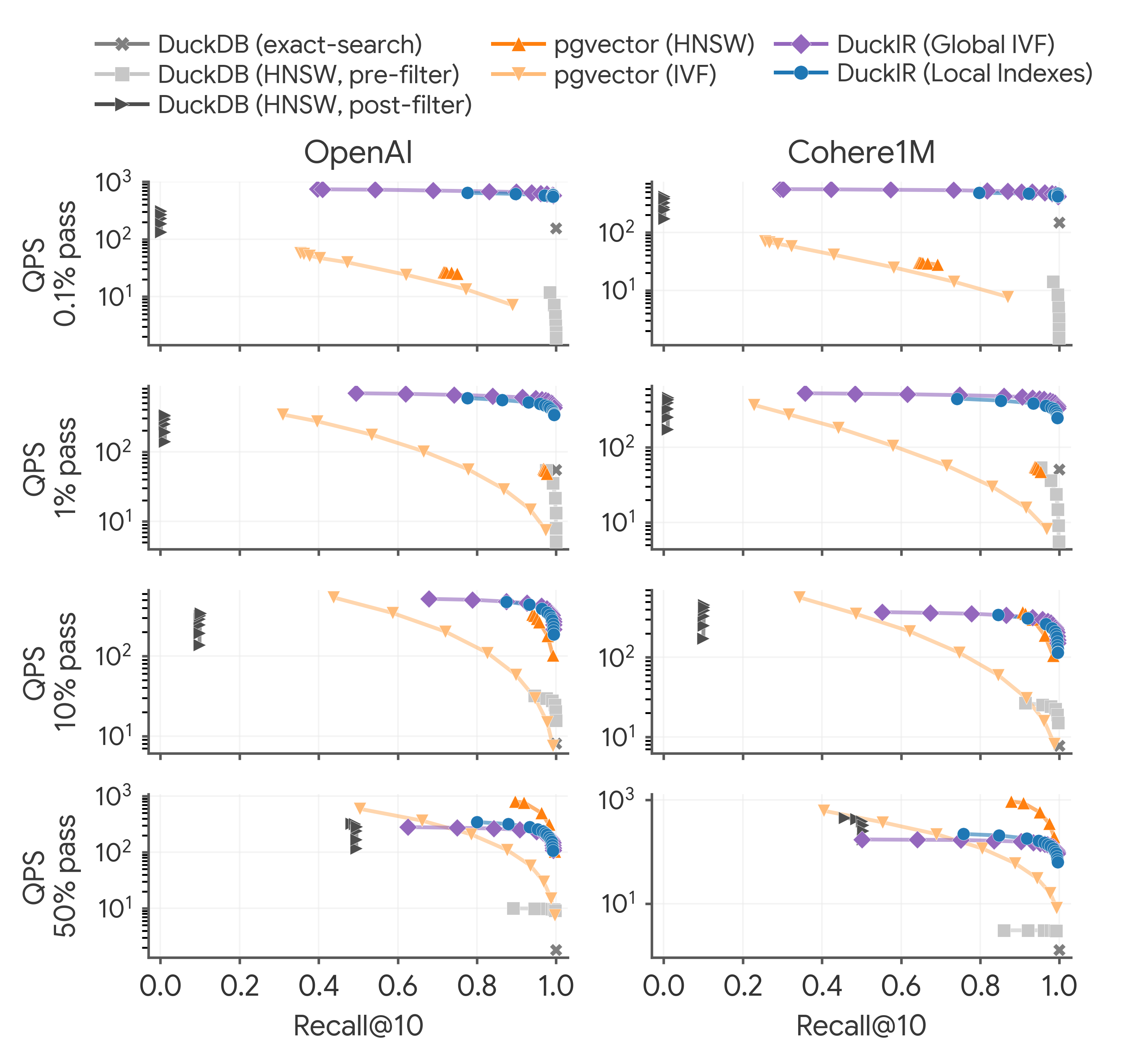}
\vspace*{-9.0mm}
\caption{Performance comparison of filtered search across different levels of selectivity (0.1\%, 1\%, 10\%, and 50\% of rows pass) on shuffled data (i.e., the filter has zero correlation to insertion order). DuckDB-VSS HNSW degrades with selectivity due to post-filtering, while pre-filtering degrades performance due to graph backtracking. Local indexes achieve similar performance to global IVF. pgvector HNSW filtered search performance degrades when very few rows pass the filter because its iterative mechanism must find at least $k$ results. }
\vspace*{-2.0mm}
\label{fig:selectivity}
\end{figure}

Figure~\ref{fig:selectivity} sweeps the selectivity of a filter with predicates on a column with a {\em shuffled} attribute. A shuffled attribute forces zero correlation between the filter and insertion order, which is the worst case for zone maps and row group pruning. pgvector HNSW is the fastest when 50\% of rows pass (2--3$\times$ faster at $\sim$90\% recall). However, its \textit{performance} degrades with fewer rows passing. DuckDB HNSW post-filtering \textit{recall} degrades heavily as fewer rows pass, because it returns fewer than $k$ rows (post-filtering: the predicate is evaluated only after the vector search). On the other hand, when half or more of the rows pass, its pre-filtering mode performance falls behind all other competitors by one to two orders of magnitude (3--10 QPS) due to backtracking the HNSW graph. DuckIR delivers $\sim$500 QPS at 90\% recall when 1\% of rows pass and still $\sim$250 QPS when 99\% pass. The pre-filtering penalty on non-selective queries stays moderate thanks to the intertwined PDX pruning kernel that adapts its work to selectivity (Figure~\ref{fig:local}). Note that DuckIR knows the predicate selectivity of every cluster before starting the vector search on each local index. In future work, we can leverage this information to switch between search strategies on a per-cluster basis.

\begin{figure}[t!]
\centering
\includegraphics[width=1.0\linewidth]{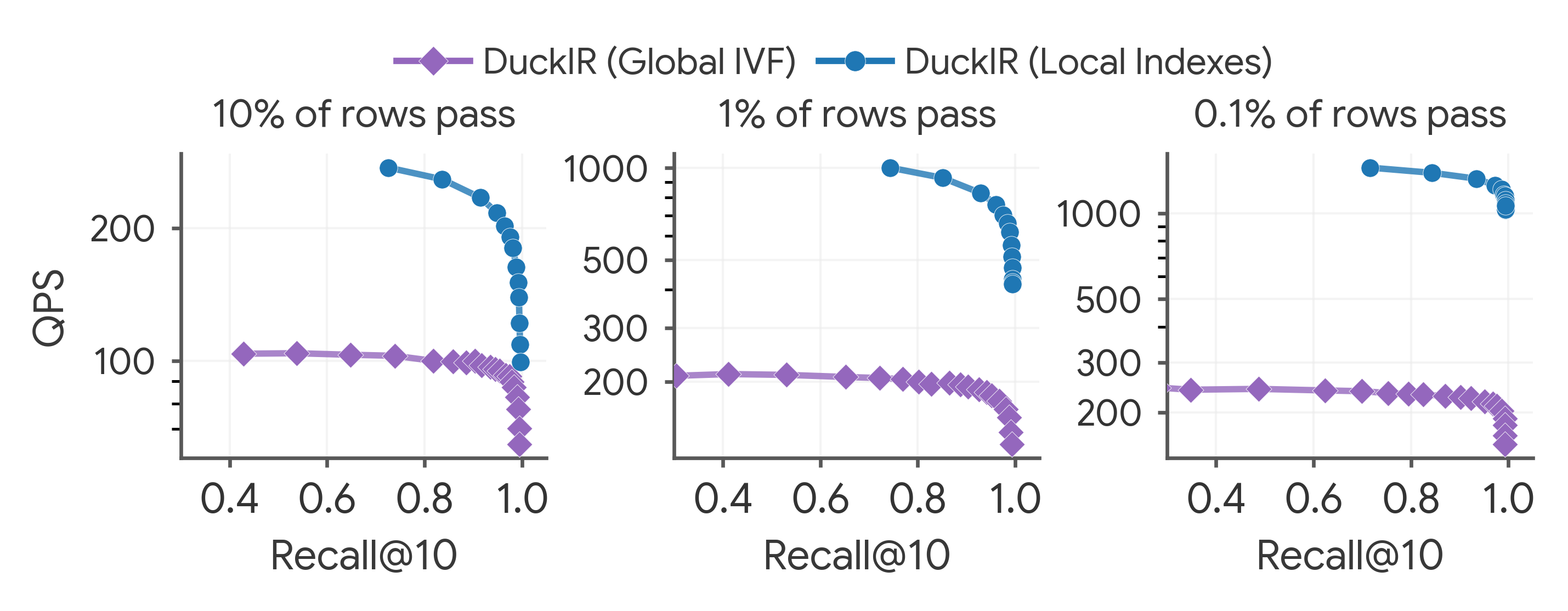}
\vspace*{-9.0mm}
\caption{Local indexes and global IVF performance in single-threaded filtered search with range filters that follow insertion order in the Cohere6M dataset. Local indexes avoid probing indexes pruned by the predicate, improving performance on highly selective queries.  }
\vspace*{-4.0mm}
\label{fig:pruning}
\end{figure}

\cwiparagraph{Row group pruning} Figure~\ref{fig:pruning} shows how local indexes compare against the global IVF baseline in Cohere6M (i.e., 49 DuckDB row groups) when creating the {\em same} total number of IVF clusters (23\,520). For this experiment, we use range predicates on insertion-ordered data where the predicate correlates with row groups (as for time-partitioned data). On selective queries ($\leq$1\% pass), local indexes prune nearly all row groups, achieving 5--6$\times$ faster queries than the global index, reaching {\em 1000 QPS at 99.9\% recall on a single thread}, demonstrating the effectiveness of sharing the storage layout with robust skipping infrastructure the database already has (zone maps).

\subsection{Query Profiling}
\begin{figure}[h]
\centering
\includegraphics[width=1.0\linewidth]{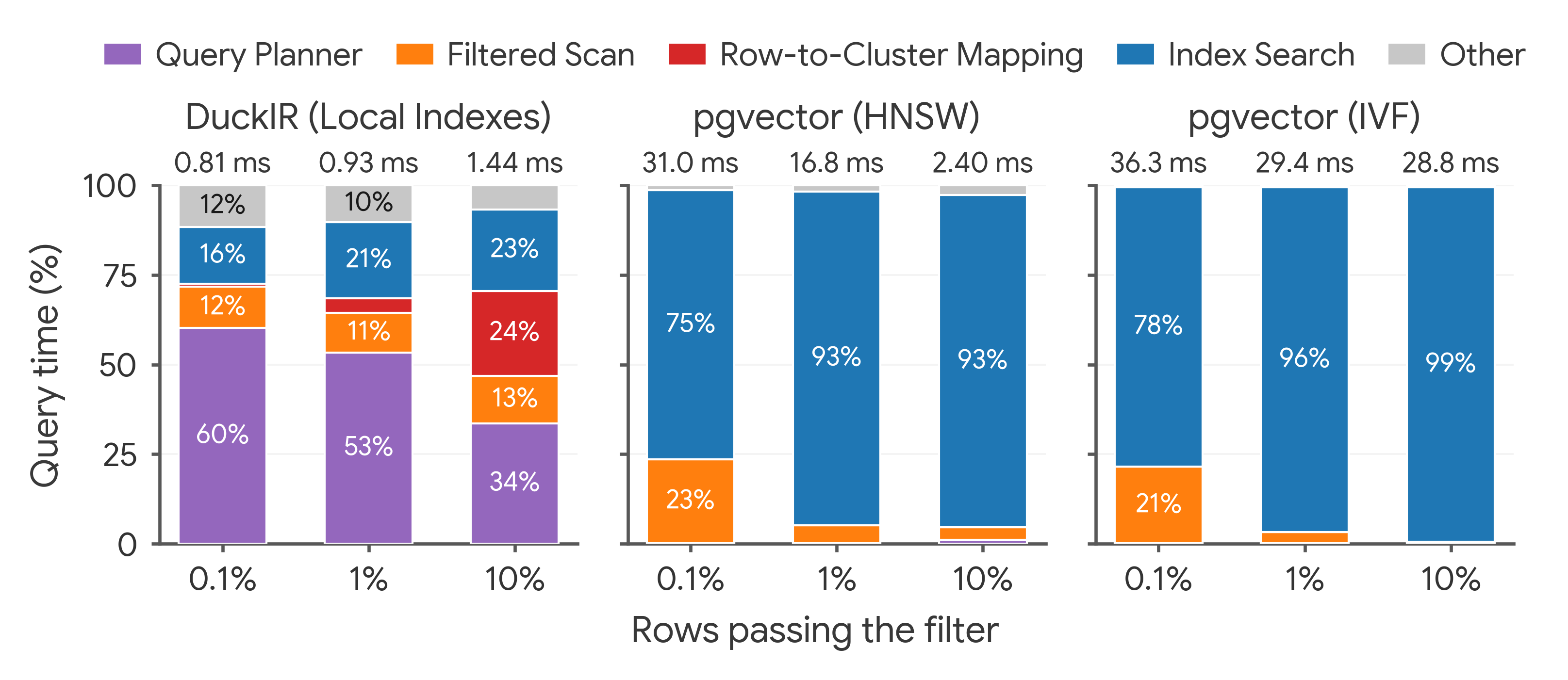}
\vspace*{-9.0mm}
\caption{Profiling of filtered searches with range predicates in the Cohere1M dataset. DuckDB's query planner overhead dominates in DuckIR. However, DuckDB's vectorized filtered scan is 70$\times$ faster than PostgreSQL when 0.1\% of tuples pass. }
\vspace*{-4.0mm}
\label{fig:profiling}
\end{figure}

Figure~\ref{fig:profiling} shows how each system spends its query time on filtered searches with range predicates in the Cohere1M dataset. Notably, DuckDB's query planner overhead (i.e., parser, binder, and query optimizer) imposes a cap of around 2000 QPS. This overhead increases with dimensionality. For instance, in OpenAI (1536 dimensions), the overhead is around 0.75ms per query (capping QPS at $\approx$1300). At 0.1\% selectivity, DuckDB's vectorized filtered scan (accelerated by row group pruning) is 70$\times$ faster than PostgreSQL's which works tuple-at-a-time. Our \texttt{rowids}-to-cluster mapping phase grows with rows passing the filter. Optimizing this phase is ongoing work. In DuckDB, ``Other'' is mostly pipeline setup, while in PostgreSQL it is allocating and freeing the index scan's structures.

In terms of index construction, 75\% of the time is spent on $k$-means, 18\% on materializing the index, and 8\% on vectors preprocessing (rotation and normalization). In ongoing work, we reduce the time spent clustering by running k-means on quantized vectors~\cite{kuffo2026stop}.

\subsection{Insertions}
\begin{figure}[t!]
\centering
\includegraphics[width=1.0\linewidth]{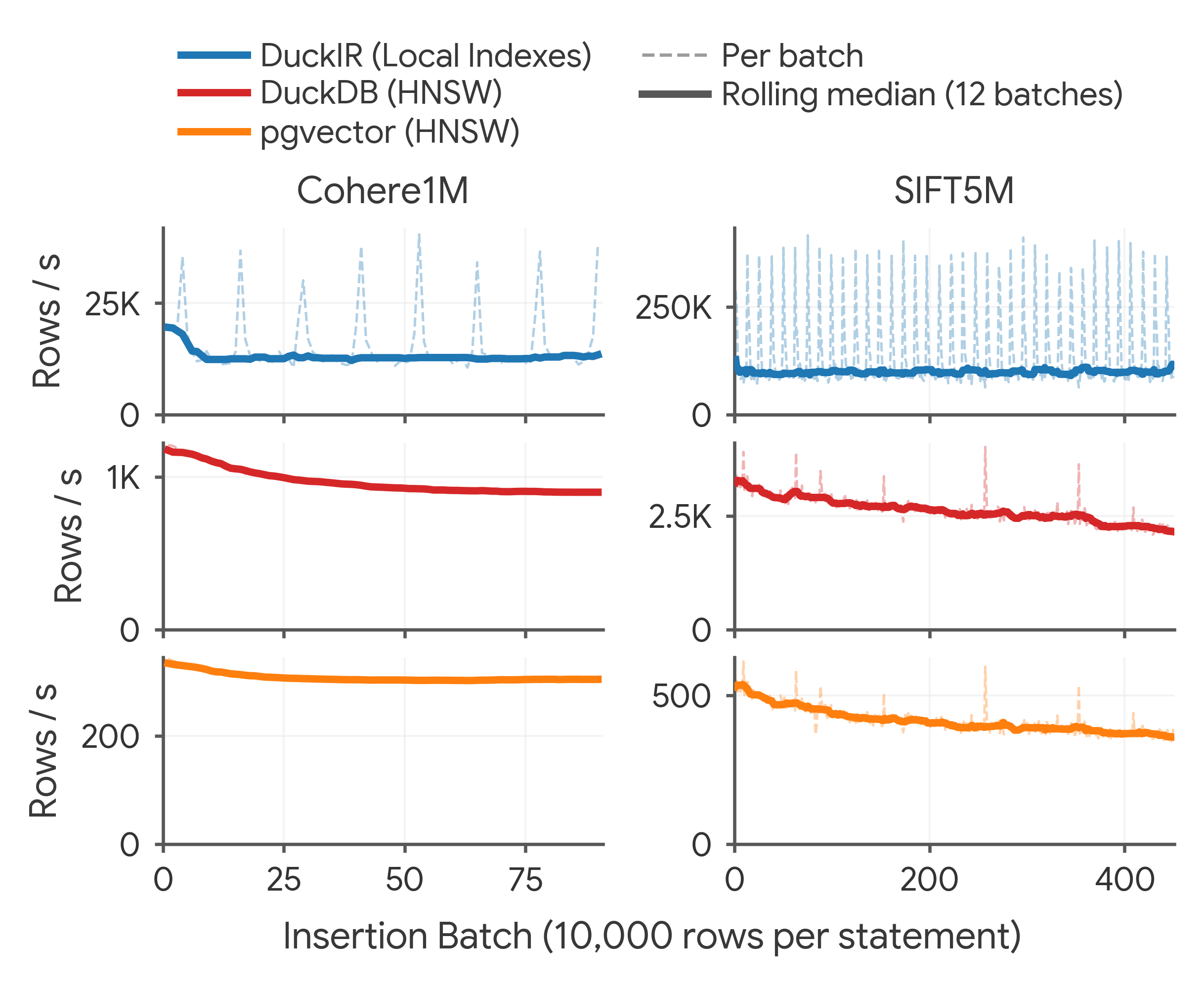}
\vspace*{-9.0mm}
\caption{Insertion performance (single-threaded) is stable in DuckIR after one row group is full and is one to two orders of magnitude higher than DuckDB HNSW and pgvector HNSW. The spikes in DuckIR reflect insertion performance when a new DuckDB row group starts. }
\vspace*{-4.0mm}
\label{fig:ingestion}
\end{figure}

\begin{figure}[t!]
\centering
\includegraphics[width=1.0\linewidth]{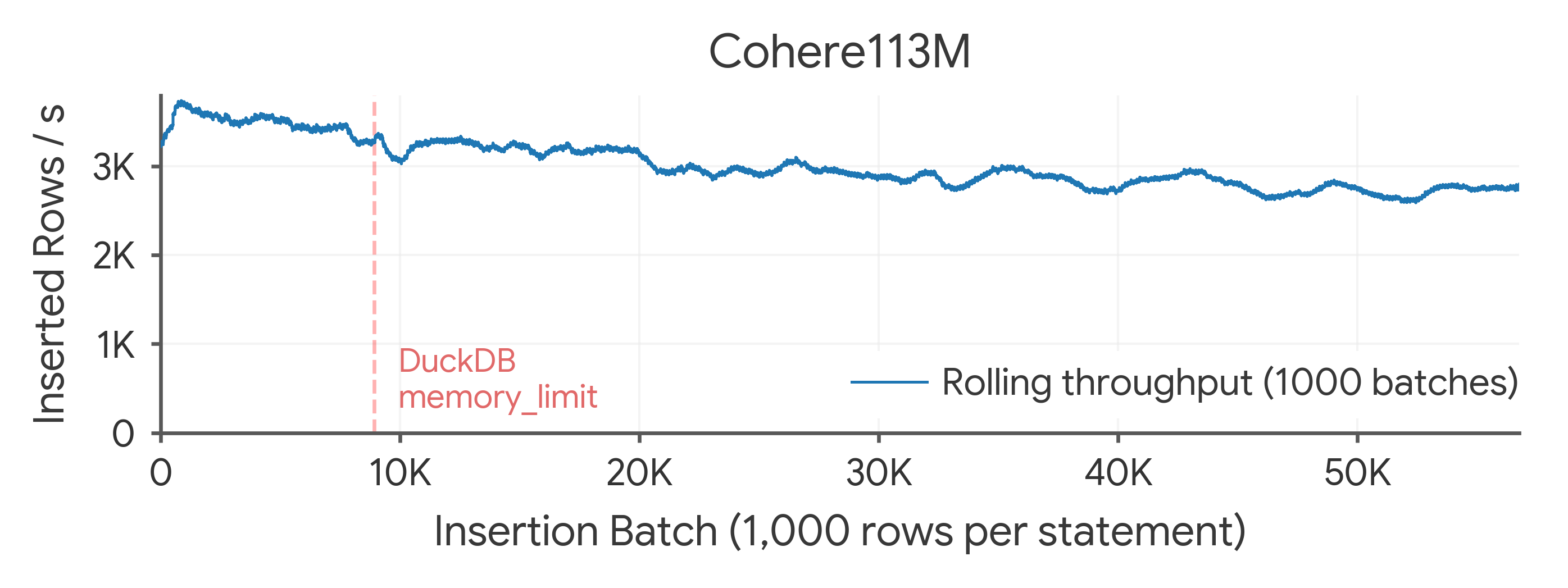}
\vspace*{-9.0mm}
\caption{In a large dataset, insertion performance (single-threaded) remains high, even when memory is saturated. }
\vspace*{-4.0mm}
\label{fig:ingestion_large}
\end{figure}

Figure~\ref{fig:ingestion} shows single-threaded performance for a stream of insertions on an index built with 10\% of the data. The remaining 90\% is inserted in batches of 10\,000 rows. Remarkably, DuckIR achieves orders of magnitude higher insertion throughput, reaching up to 250\,000 rows per second on the SIFT dataset and 12\,000 in the Cohere1M dataset. More importantly, DuckIR's ingestion performance does not degrade with data size, thanks to local indexes. Figure~\ref{fig:ingestion_large} shows this holds even on the Cohere113M dataset, with 432 GiB of embeddings. In this large-scale experiment, we build the index with 50\% of the data and SQ8 quantization. 

\begin{figure}[t!]
\centering
\includegraphics[width=1.0\linewidth]{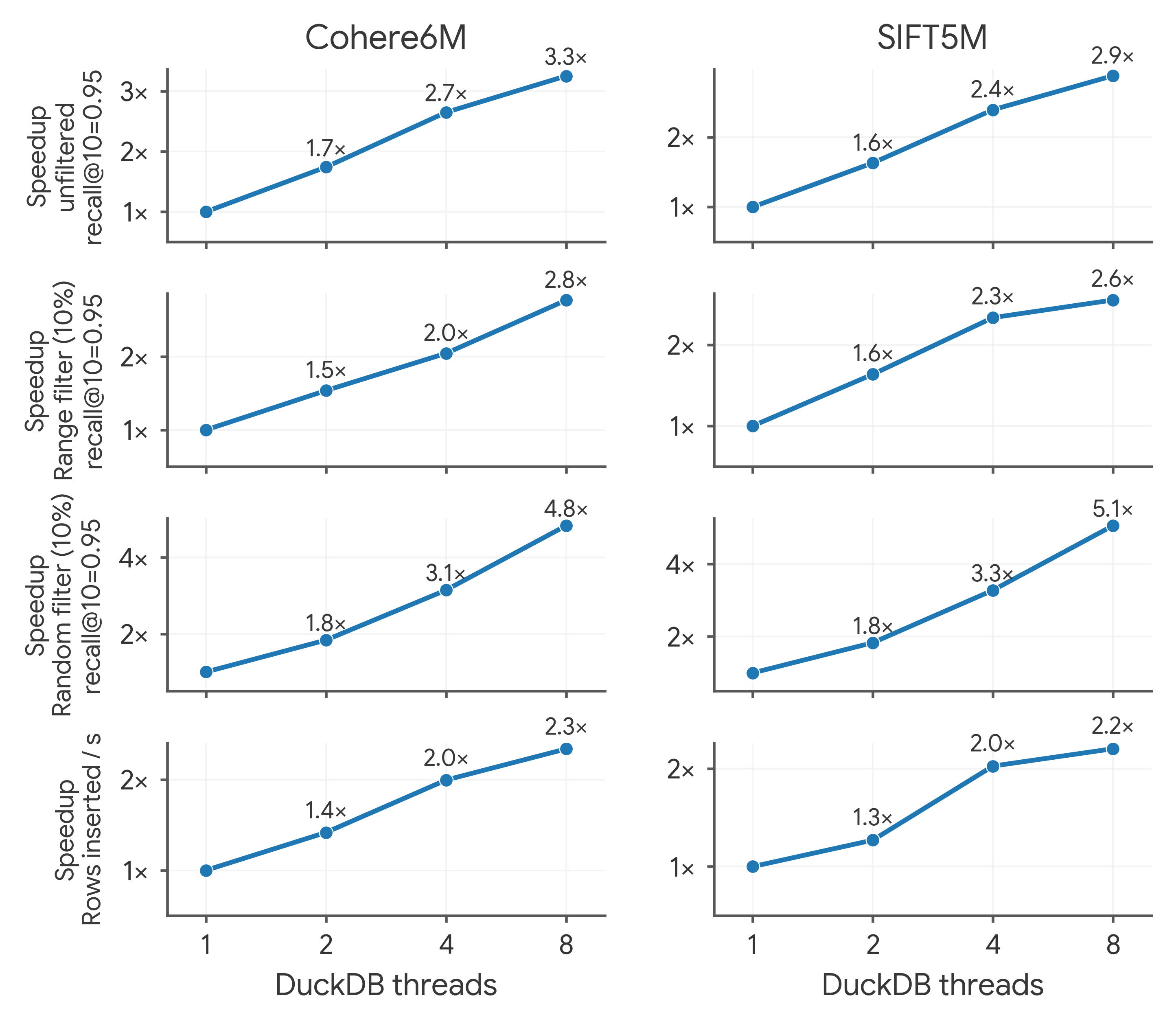}
\vspace*{-9.0mm}
\caption{DuckIR scaling is not linear with respect to DuckDB threads. The query planner overhead bounds all searches. Filtered search cannot parallelize more than the number of row groups that qualify the predicate. Insertions scale the worst because DuckDB's parallel \texttt{INSERT} on the table slows down as more threads are added. }
\vspace*{-4.0mm}
\label{fig:scaling}
\end{figure} 

\subsection{Scaling}
Figure~\ref{fig:scaling} shows DuckIR performance as the number of threads increases. DuckIR scaling is not linear with respect to DuckDB threads. This is because all searches are bounded by query planner overhead. In filtered search, the degree of parallelism depends on how many row groups satisfy the predicate. As a result, a random filter whose qualifying rows are from all row groups scales better than a range filter, whose qualifying row groups are, in the case of the experiment, fewer than the available threads (i.e., at 10\% rows passing, a range filter explores 5 row groups in both datasets). For insertions, we measure DuckDB's parallel \texttt{INSERT} on the table slowing down with more threads, while DuckIR's \texttt{Sync}, which materializes vectors into the vector index, scales 3$\times$ with 4 threads. Improving DuckIR's scaling is ongoing work.

\subsection{Quantization Schemes (SAQ-PDX)}
\begin{figure}[t!]
\centering
\includegraphics[width=1.0\linewidth]{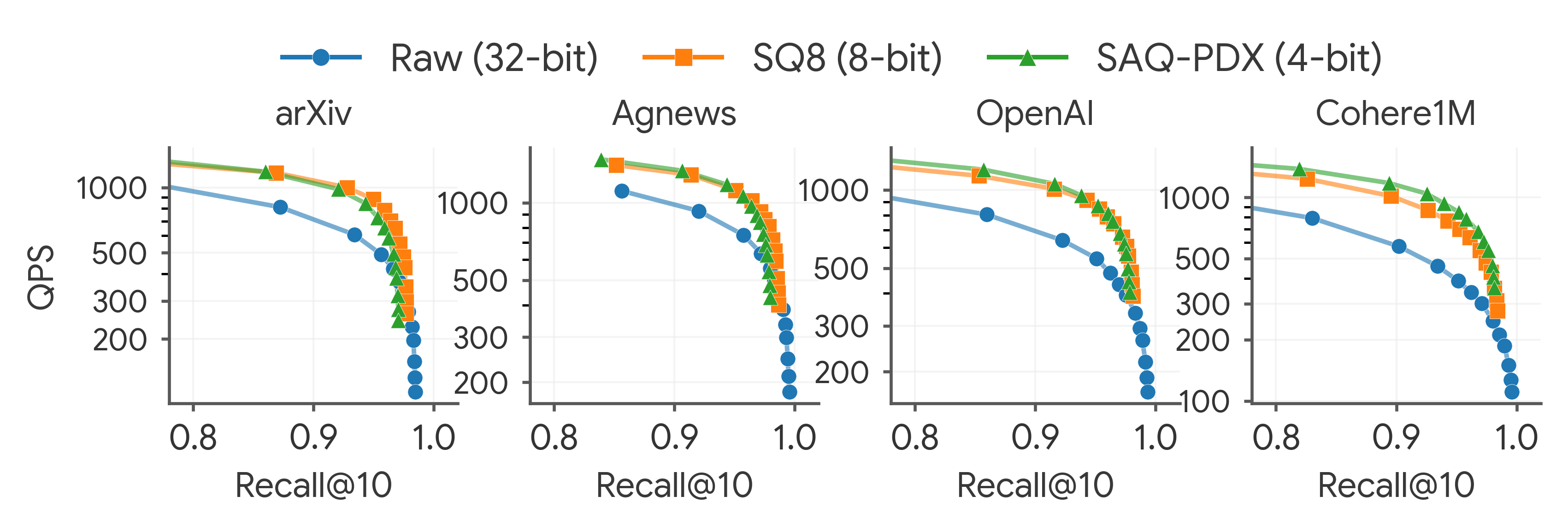}
\vspace*{-9.0mm}
\caption{Performance of quantization methods on DuckIR. SQ8 and SAQ-PDX reduce data size and accelerate queries.  }
\vspace*{-4.0mm}
\label{fig:quantization}
\end{figure}

\begin{figure}[t!]
\centering
\includegraphics[width=1.0\linewidth]{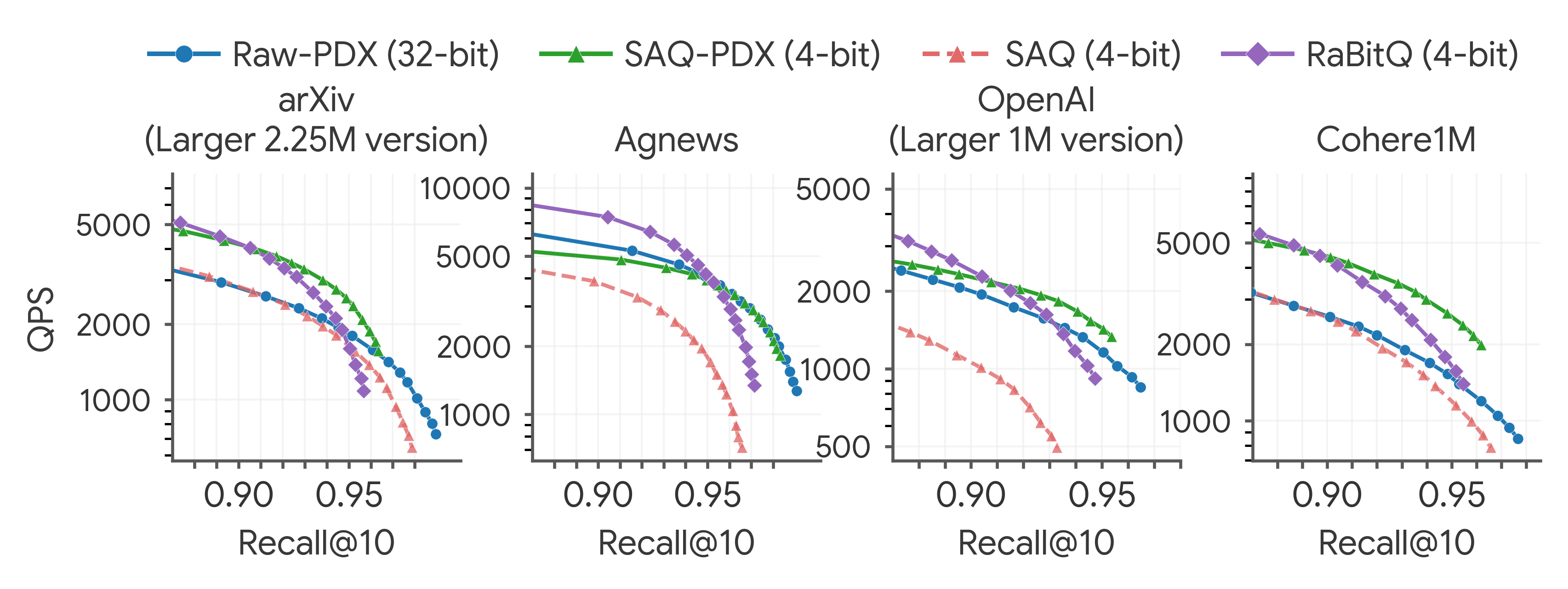}
\vspace*{-9.0mm}
\caption{Performance comparison of 4-bit quantization methods in an in-memory IVF index outside of a data system. SAQ-PDX takes the upper hand at higher recall levels.}
\vspace*{-4.0mm}
\label{fig:quantization_santadlone}
\end{figure}

Figure~\ref{fig:quantization} shows the performance curves of our three quantization methods in DuckIR: Raw (32 bits), SQ8 (scalar quantization of 8 bits), and SAQ-PDX (SAQ quantization of 4 bits accelerated with PDX's pruning kernels). Vector quantization reduces data size and accelerates all queries. Remarkably, SAQ-PDX is as fast as PDX's optimized SQ8 distance kernels, while using 2$\times$ less data, giving the best tradeoff among data size, quality, and speed. Figure~\ref{fig:quantization_santadlone} compares SAQ-PDX with other quantization techniques in an in-memory IVF index as standalone libraries (without any overhead from a data system). We compare SAQ-PDX against SAQ (4-bit), RaBitQ (4-bit), and Raw-PDX as a baseline. For SAQ, we used the original author's implementation, and for RaBitQ, we used the RaBitQ-Library\footnote{\url{https://github.com/VectorDB-NTU/RaBitQ-Library}}. At recall $<$ 0.95, RaBitQ takes the upper hand. This is because SAQ's preprocessing is more expensive than RaBitQ's, which is proportionally more costly when scanning less data. However, at higher recall levels, SAQ-PDX wins the data size, quality, and speed tradeoff, achieving higher recall than RaBitQ.

\cwiparagraph{Limitations of SAQ} SAQ is data-dependent, which puts it at a disadvantage compared with RaBitQ when handling drift. In DuckIR, SAQ circumvents this by using local indexes. However, this requires transforming the query independently for each local index it must probe, resulting in query latencies dominated by preprocessing, which is more expensive in SAQ than in RaBitQ. Both methods pose challenges for index maintenance. This is because vectors are encoded as residuals relative to their cluster centroid, requiring intra-cluster movement to access the raw vectors for re-encoding. This is inefficient in DuckDB, where the smallest fetching unit from secondary storage is 256 KiB. This relatively large block size also inhibits the use of the classic 1-bit RaBitQ estimation followed by full-precision reranking used in other vector systems~\cite{remoteann, turbopuffer}. This is because the reranking stage requires random access to vectors scattered across the table, each requiring fetching the entire vector block (256 KiB). We have also observed degraded SAQ performance at dimensionalities $<$ 256. For these reasons, DuckIR currently defaults to SQ8, as we are still evaluating which quantization method best fits its lightweight ingestion and maintenance.

\pagebreak

\subsection{Out-of-core}\label{sec:eval:outofcore} 
Table~\ref{tab:ablation} shows an ablation study of the three techniques proposed in Section~\ref{sec:implementation} to accelerate queries when the vector index does not fit in memory (i.e., cluster storage order, cluster's tiered cache with DuckDB's eviction queues, and 1-bit RaBitQ sketches). For this experiment, we used the Cohere113M dataset (113.5M $\times$ 1024) under different memory budgets. Index build time degrades gracefully when the index no longer fits in memory, thanks to local indexes. We present the p50 latency of unfiltered search when running 1,000 queries ($k$=10, $n\_probe$=24, 12 threads). 1-bit RaBitQ sketches contribute the most to high performance. However, at an 8 GiB budget, the sketches also spill to disk, reducing their gains. Using a tiered cache helps only when data starts spilling to disk and it accelerates queries up to 2$\times$. Our design with DuckDB eviction queues first evicts DuckDB blocks containing infrequently accessed clusters under memory pressure, rather than the default policy. Finally, the enhanced storage order brings modest improvements, simply because the default cluster order returned by SuperKMeans, used as a baseline, already preserves some spatial cohesiveness. 

\begin{table}[t!]
\renewcommand{\tabcolsep}{1.5pt}
\centering
\caption{Ablation study of DuckIR on Cohere113M under different memory budgets. DuckIR index build degrades gracefully as memory budget decreases. 1-bit RaBitQ sketches contribute the most to high performance. $\downarrow$ indicates slowdown relative to the search with all optimizations enabled. }
\vspace*{-4mm}
\label{tab:ablation}
\resizebox{1.0\columnwidth}{!}{%
\begin{tabular}{llcccc}
\hline
 & & \textbf{No cap} & \textbf{32 GiB} & \textbf{16 GiB} & \textbf{8 GiB} \\
\hline
\multirow{6}{*}{\textbf{\begin{tabular}[c]{@{}c@{}}SQ8\\PDX\end{tabular}}} & Index Build (s) & 1052 & 1068 & 1133 & 1721 \\
 & Unfiltered Search (ms) & 28 & 30 & 145 & 348 \\
 & - NO storage order & 29 & 31 (1.02x $\downarrow$) & 160 (1.1x $\downarrow$) & 368 (1.06x $\downarrow$) \\
 & - NO tiered cache & 28 & 40 (1.3x $\downarrow$) & 289 (2.0x $\downarrow$) & 625 (1.8x $\downarrow$) \\
 & - NO sketches & 628 (22.2x $\downarrow$) & 917 (30.2x $\downarrow$) & 1408 (9.7x $\downarrow$) & 1790 (5.1x $\downarrow$) \\
 & - NO optimizations & 1396 (49.2x $\downarrow$) & 1677 (55.2x $\downarrow$) & 1981 (13.6x $\downarrow$) & 2178 (6.3x $\downarrow$) \\
\hline
\multirow{6}{*}{\textbf{\begin{tabular}[c]{@{}c@{}}SAQ\\PDX\end{tabular}}} & Index Build (s) & 896 & 891 & 909 & 1443 \\
 & Unfiltered Search (ms) & 27 & 28 & 142 & 346 \\
 & - NO storage order & 27 & 28 & 149 (1.05x $\downarrow$) & 367 (1.06x $\downarrow$) \\
 & - NO tiered cache & 27 & 28 & 254 (1.8x $\downarrow$) & 610 (1.8x $\downarrow$) \\
 & - NO sketches & 263 (9.8x $\downarrow$) & 379 (13.6x $\downarrow$) & 687 (4.8x $\downarrow$) & 1043 (3.0x $\downarrow$) \\
 & - NO optimizations & 468 (17.4x $\downarrow$) & 756 (27.0x $\downarrow$) & 1164 (8.2x $\downarrow$) & 1400 (4.0x $\downarrow$) \\
\hline
\end{tabular}
}
\vspace*{-3mm}
\end{table}

\section{Demonstration}\label{sec:demo}

We will showcase DuckIR live with pre-recorded runs aligned to the paper's claims. For this, we are going to use the Cohere6M dataset preloaded in a DuckDB table. \textbf{Experiment 1: Indexing speed.} We race \texttt{CREATE INDEX} in DuckIR against DuckDB VSS' HNSW. In the demonstration, DuckIR finishes in seconds while HNSW takes minutes. Next, we issue a bulk \texttt{INSERT} that creates additional row groups and show that only the new row groups are clustered. \textbf{Experiment 2: Filtered search.} We issue 2 hybrid queries combining vector search with i) a date range predicate ($\approx$5\% selectivity) and ii) a categorical equality predicate ($<1$\% selectivity). After the queries execute, we show the number of row groups pruned by zone maps and partitions skipped. Finally, we run the same queries with DuckDB VSS HNSW, which results in incomplete results (post-filtering) or slow queries (pre-filtering).


\section{Beyond DuckIR: Local Indexes\\ for Data Lakes and More}\label{sec:outlook}

In this work, we chose to implement our ideas in DuckDB. However, we believe any storage organized in immutable files with horizontal chunks can carry local indexes. For instance, Parquet row groups, Lance fragments~\cite{lance}, Vortex or FastLanes chunks~\cite{afroozeh2023fastlanes}. Note that a local vector index is small, only consisting of centroids, assignments, and optionally aggressively quantized vectors (e.g., 1-bit RabitQ~\cite{rabitq}, 4-bit SAQ-PDX). Hereby, local indexes can be embedded in the file itself next to the zone maps. Alternatively, the local index can be stored as a sidecar file referenced by the lakehouse catalog metadata (Iceberg, Delta, DuckLake~\cite{ducklake}). 
Because the data files are immutable, the local index that enables vector search is too. Hereby, avoiding protocol invalidation, maintenance overhead, and drift. Compaction of files might happen, triggering rewrites of files. However, with local indexes, these vectors can be indexed at ingestion speed. This sketches a serverless lakehouse VSS architecture where {\em any} engine that reads the format gets indexes that can do efficient (un)filtered vector search and row group pruning (e.g., via min-max metadata~\cite{zimmerer2025pruning}) as file skipping.

The same argument applies beyond vectors. For instance, per-row-group text indexes (posting lists with corpus statistics merged at query time) and geo indexes (per-row-group R-trees or S2/H3 sketches) share every property we exploited: build-on-ingest, immutability, pruning, and parallel merge of small per-group results. Remarkably, local indexing is a general pattern for attaching {\em search} to columnar storage using the index as block metadata, ~\textit{rather than an external library or a second specialized database bolted to the side}.

\section{Related Work}

Systems that use a variant of local indexes are Lance (with its independent segment models)~\cite{lance} and SingleStore-V~\cite{chen2024singlestore}, which create a vector index per ingested segment. SingleStore's vector API is pluggable; hence, the vector library remains somewhat of a black box, creating architectural mismatches between host and index---which, e.g., have different fine-grained I/O- (if any) and transactional models. It uses pgvector-like post-filtering and also benefits from segment pruning via min/max zone maps, though over time it merges segment indexes back into a global LSM tree. On the other hand, Lance's mode most similar to DuckIR (i.e., independent segment models) treats each index as an independent monolith, without fully pushing down predicates to the vector search. In contrast, DuckIR fully skips a local index if a predicate can prune its row group. Furthermore, the heap built during a search shares each local index's search state, improving the speed of all parallel searches. Lance integrates a vector index with data files and is the closest in spirit to our vision of local indexes in lakehouses.

There has been research on making global indexes updatable without degrading search quality and being adaptive to drift (e.g., SPFresh~\cite{xu2023spfresh}, Quake~\cite{mohoney2025quake}). We fully sidestep the maintenance challenge thanks to local indexes. On the other hand, filtered-search research largely relies on building specialized hybrid indexes~\cite{filtereddiskann,patel2024acorn} or picks strategies by cost model~\cite{wei2020analyticdb}. In contrast, we exploit the host database vectorized engine to be predicate-agnostic, aligning with~\cite{liu2026fast, filteredsurvey}. 
\section{Conclusion}\label{sec:conclusion}

We argue that vector search does not have to be a foreign body inside a database. We introduce DuckIR, a DuckDB extension that creates one local vector index per row group and integrates PDX vector search into the system. Local indexes makes vector indexing as cheap as ingestion (thanks to SuperKMeans), resilient to distribution drift and parallelizable. Furthermore, the deeply integrated PDX index perfectly fits filtered vector search as it can intertwine arbitrary pushed-down SQL predicates inside its pruning mechanism, down to skipping whole row groups via zone maps. Remarkably, local indexes keep search performance competitive with heavier graph-based indexes thanks to the raw speed of PDX. We think the local-index pattern generalizes to file formats, data lakes, and other search modalities. 

\bibliographystyle{ACM-Reference-Format}
\bibliography{pdxearch}

\end{document}